\documentclass[
reprint,
superscriptaddress,
 amsmath,amssymb,
 aps,
prl,
floatfix,
longbibliography,
]{revtex4-2}

\usepackage{graphicx}
\usepackage{dcolumn}
\usepackage{bm}
\usepackage[hidelinks]{hyperref}

\newcommand{\SMref}{\cite{Note1}}
\newcommand{\ket}[1]{|#1\rangle}

\begin{document}

\title{Resonance Fluorescence and Autler--Townes Spectra of a Bichromatically Driven Artificial Atom}

\author{V. V. \surname{Voskresenskii}}
 \email{voskresenskii.vv@phystech.edu}
 \affiliation{Laboratory of Artificial Quantum Systems, Moscow Institute of Physics and Technology, 141701 Dolgoprudny, Russia}

\author{A. Yu. \surname{Dmitriev}}
 \affiliation{Laboratory of Artificial Quantum Systems, Moscow Institute of Physics and Technology, 141701 Dolgoprudny, Russia}

\author{A. N. \surname{Bolgar}}
  \affiliation{Laboratory of Artificial Quantum Systems, Moscow Institute of Physics and Technology, 141701 Dolgoprudny, Russia}

\author{O. V. \surname{Astafiev}}
 \affiliation{Skolkovo Institute of Science and Technology, Nobel Street 3, 143026 Moscow, Russia}
 \affiliation{Laboratory of Artificial Quantum Systems, Moscow Institute of Physics and Technology, 141701 Dolgoprudny, Russia}

\author{A. V. \surname{Vasenin}}
 \affiliation{Laboratory of Artificial Quantum Systems, Moscow Institute of Physics and Technology, 141701 Dolgoprudny, Russia}
 \affiliation{Skolkovo Institute of Science and Technology, Nobel Street 3, 143026 Moscow, Russia}

\begin{abstract}
We experimentally study the resonance fluorescence (RF) of a superconducting artificial atom under bichromatic excitation. Two near-resonant tones dress the quantum states of a two-level emitter into Floquet states. The incoherent RF spectra reveal two main regimes: a series of resolved sidebands when the tone separation exceeds the natural linewidth, and a continuous band when it is smaller. An Autler--Townes probe also shows the dressed level spreading into a band. A two-level model, with a third level for the probe, describes both regimes.
\end{abstract}

\maketitle

\begin{figure}[t]
    \centering
    \includegraphics[width=1\linewidth]{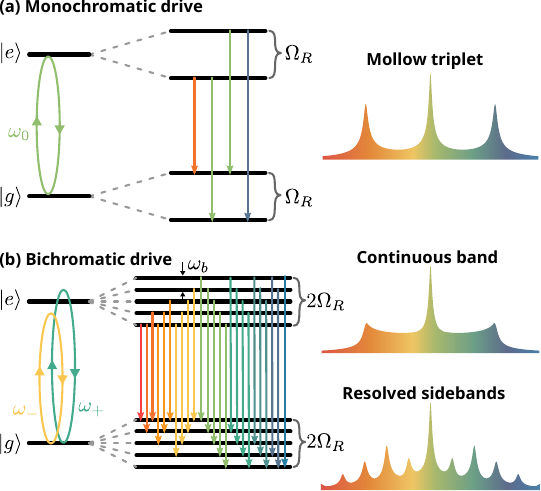}
    \caption{Dressing of a two-level atom and its RF spectra (sketch; spectra from the model). (a) One resonant tone with Rabi frequency $\Omega_R$ splits each level into a doublet and gives the Mollow triplet. (b) Two symmetric tones at $\omega_\pm$ spread each level into a ladder of Floquet states spaced by $\omega_b$ over a range of $2\Omega_R$. Here and in the rest of the text, $\Omega_R$ is the Rabi frequency of each tone; for $\omega_b\to0$, the two tones act as one tone with Rabi frequency $2\Omega_R$. The transitions between the ladders give resolved sidebands for $\omega_b\gg\Gamma_1$. For $\omega_b\lesssim\Gamma_1/2$ the sidebands overlap into a continuous band.}
    \label{fig:splitting}
\end{figure}

\textit{Introduction.} --- Resonance fluorescence (RF), the light scattered by a driven emitter, shows directly how a strong field dresses the quantum states of matter: under a resonant drive the emission splits into the Mollow triplet \cite{mollow_power_1969} [Fig.~\ref{fig:splitting}(a)]. Superconducting artificial atoms strongly coupled to an open waveguide emit almost all their radiation into it \cite{astafiev_resonance_2010,hoiMicrowaveQuantumOptics2013,roy_colloquium_2017}, so their RF spectra, including its incoherent part, can be measured clearly \cite{abdumalikovDynamicsCoherentIncoherent2011,joshiResonanceFluorescenceChiral2023}. Such measurements in the microwave range remain challenging due to low scattering power and large amplifier noise. The dressed states can also be probed by Autler--Townes (AT) spectroscopy on a transition to a higher level \cite{baurMeasurementAutlerTownesMollow2009}.

The second drive tone makes the dressing time dependent. A two-level atom driven by two tones is the simplest doubly dressed system, and its response is rich \cite{ficekSpectroscopyPolychromaticFields2000}: multiphoton and parametric resonances \cite{bonch-bruevichSubradiativeStructureAbsorption1979,chakmakjianObservationResonancesSubharmonics1988,papademetriouOpticalSubharmonicRabi1992,panAbsorptionSpectraSuperconducting2017,prosnitzMultiplePhotonTransitions1977}, gain for a weak second tone \cite{wuObservationAmplificationStrongly1977,gruneisenInducedGainModified1988}, splitting of each Mollow peak into a triplet \cite{yuDrivingDrivenAtom1997}, and phase sensitivity \cite{wuPhasesensitiveDynamicsBichromatically1994}. Bichromatic RF has been measured on an atomic beam \cite{zhuResonanceFluorescenceTwolevel1990} and on quantum dots \cite{peirisBichromaticResonantLight2014,heDynamicallyControlledResonance2015,gustinHighresolutionSpectroscopyQuantum2021}, recently also under hybrid acousto-optical double dressing \cite{zhanHybridAcoustoOpticalDouble2026}. The RF of a transmon driven by a tone and a cavity field approaches the bichromatic case as the cavity field grows \cite{ruanDynamicsResonanceFluorescence2024a}. The incoherent RF of a flux-modulated transmon shows a related sideband structure \cite{redchenkoTunableDirectionalPhoton2023}. Probe spectroscopy finds the doubly dressed levels split into many quasilevels, in AT spectra \cite{papademetriouAutlerTownesEffectAtom1996,greentreePolychromaticExcitationTwolevel1999,panDynamicallyModulatedAutlerTownes2017} and in electromagnetically induced transparency \cite{jayaseelanElectromagneticallyinducedtransparencySpectraRydberg2023}. Frequency modulation splits the levels of superconducting qubits in the same way \cite{silveriQuantumSystemsFrequency2017}.

When the tone separation is well below the natural linewidth of the emitter, theory predicts a different spectrum. The sidebands, which come from transitions between Floquet states, overlap into a continuous band \cite{yanControllableSidebandsResonance2023}. A related continuum was predicted for two independent tones of equal frequency and unequal intensity \cite{freedhoffResonanceFluorescenceAutlerTownes1997}. Some earlier experiments with bichromatic drives measured the coherent wave-mixing comb \cite{dmitrievQuantumWaveMixing2017,dmitrievProbingPhotonStatistics2019,azizTunableFrequencyConversion2026} or drove two different transitions of a transmon \cite{guninResonanceFluorescenceThreeLevel2025}. Others resolved sidebands, but at tone separations far above the linewidth \cite{zhuResonanceFluorescenceTwolevel1990,gustinHighresolutionSpectroscopyQuantum2021}. Spectra for two lasers of equal frequency have been measured on quantum dots \cite{peirisBichromaticResonantLight2014,heDynamicallyControlledResonance2015}. For two equal tones at a finite separation comparable to or below the linewidth, the incoherent spectrum has been predicted theoretically \cite{yanControllableSidebandsResonance2023} but remains largely unexplored experimentally.  Single artificial atoms allow us to measure the evolution of spectra from a continuous band to resolved sidebands and compare with conventional RF spectra. 

\begin{figure*}[t]
    \centering
    \includegraphics[width=\textwidth]{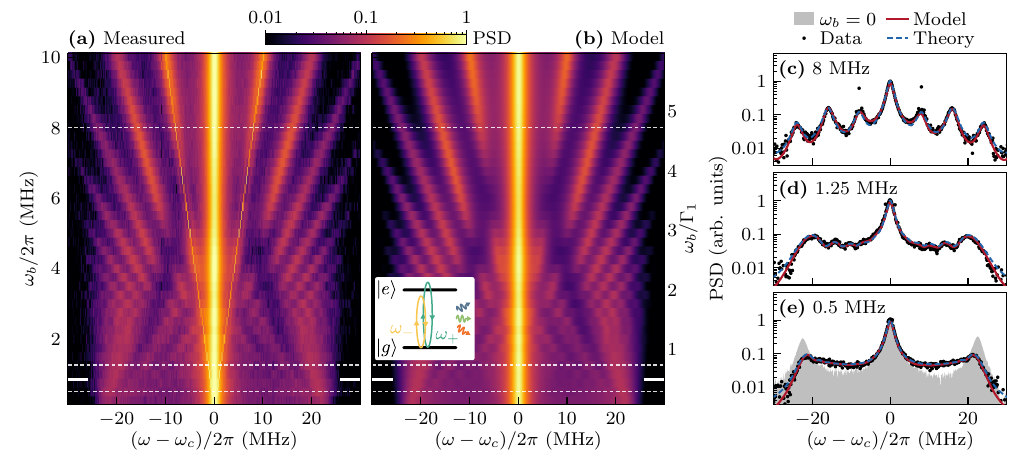}
    \caption{Bichromatic RF of the transmon. (a) Measured incoherent RF power spectral density (PSD) versus $\omega_b$ (right axis: $\omega_b/\Gamma_1$) and (b) the two-level-atom model; log color scale. Inset of (b): the two tones drive $\ket{g}$--$\ket{e}$, and the emission near $\omega_c$ is detected. The PSD is normalized (arbitrary units), and the fitted background is subtracted. Dashed lines mark the cuts, and the short bars on the left and right edges mark $\omega_b=\Gamma_1/2$. (c)--(e) Cuts at the $\omega_b/2\pi$ given in each panel, on a log scale: data (dots), model (solid), theory of Ref.~\cite{yanControllableSidebandsResonance2023} at $\delta\omega_0=0$ with no free amplitude (dashed). Shaded in (e): incoherent part of the Mollow triplet at $\omega_b=0$. The narrow peaks at $\pm\omega_b$ are residual drive.}
    \label{fig:fluorescence}
\end{figure*}

Here we measure the incoherent RF and the AT spectra of a transmon side-coupled to a coplanar waveguide. We drive it with two tones of equal amplitude placed symmetrically about its transition frequency. We decrease the tone separation from well above the natural linewidth $\Gamma_1$ to below it. Over this range the RF spectrum changes from resolved sidebands into a continuous band [Figs.~\ref{fig:splitting}(b) and \ref{fig:fluorescence}].

\textit{Model.} --- Consider a two-level atom with transition frequency $\omega_0$, driven by two tones at $\omega_\pm=\omega_c\pm\omega_b$ that have the same Rabi frequency $\Omega_R$. In the frame rotating at the central frequency $\omega_c$ and within the rotating-wave approximation, its Hamiltonian is 
\begin{equation}
    \hat{H}(t) = \frac{\hbar\delta \omega_0}{2} \hat{\sigma}_z + \hbar\Omega_R \hat{\sigma}_x \cos(\omega_b t),
    \label{eq:ideal}
\end{equation}
where $\delta\omega_0=\omega_0-\omega_c$ is the central detuning and $\omega_b=(\omega_+-\omega_-)/2$ is the beat frequency, half the tone separation. Relaxation at rate $\Gamma_1$ and pure dephasing at rate $\Gamma_\phi$ enter through a Lindblad master equation. With them, Eq.~(\ref{eq:ideal}) is also the model that we fit to the data below~\footnote{See Supplemental Material, appended to this paper, for the device and measurement and for the model and the computed spectra, which includes Refs.~\cite{carmichaelStatisticalMethodsQuantum1999,chenPeriodicallyDrivenOpen2024,mollow_power_1969,mollowStimulatedEmissionAbsorption1972,Vasenin2024CoherentPulses}.}. Since $\hat{H}(t)$ has the period $2\pi/\omega_b$, the driven atom has Floquet states, whose quasienergies are defined modulo $\omega_b$ \cite{shirleySolutionSchrodingerEquation1965,chenPeriodicallyDrivenOpen2024}.

Figure~\ref{fig:splitting} gives the intuitive picture. Under a single resonant tone ($\omega_b=0$ with zero phase shift, where the two tones add up to one with Rabi frequency $2\Omega_R$) the dressed doublets give the Mollow triplet \cite{mollow_power_1969}. The beat of two symmetric tones sweeps the dressed splitting as $2\Omega_R|\cos\omega_b t|$ and turns each level into a ladder of Floquet states spaced by $\omega_b$. The atom emits on transitions between these states \cite{yanControllableSidebandsResonance2023}. For a fast beat, $\omega_b\gg\Gamma_1$, these transitions give resolved sidebands spaced by $\omega_b$. For a beat slower than the decay, $\omega_b\lesssim\Gamma_1/2$, the sidebands are closer than their width. They overlap into a continuous band between $\omega_c-2\Omega_R$ and $\omega_c+2\Omega_R$. This band consists of the Mollow sidebands of every instantaneous splitting. The same dressing is seen from the level $\ket{e}$: a weak probe of the $\ket{e}$--$\ket{f}$ transition finds $\ket{e}$ spread into a band $(-\Omega_R,\Omega_R)$.

\textit{Experiment and methods.} --- Our artificial atom is a transmon qubit \cite{koch_charge-insensitive_2007} strongly coupled to a coplanar waveguide. The measurement scheme is the same as in Ref.~\cite{Vasenin2024CoherentPulses}. At its upper sweet spot $\omega_0/2\pi\approx 4.978$~GHz, and the anharmonicity is $\alpha/2\pi\approx-0.35$~GHz. The fit below gives $\Gamma_1/2\pi=1.69\pm0.05$~MHz and $\Gamma_\phi\lesssim0.1\Gamma_1$. Two tones of equal amplitude at $\omega_\pm=\omega_c\pm\omega_b$ drive the $\ket{g}$--$\ket{e}$ transition symmetrically about the central frequency $\omega_c$, close to $\omega_0$.

We measured RF spectra at 40 beat frequencies $\omega_b/2\pi=0.25$--$10$~MHz, i.e., $\omega_b/\Gamma_1\approx 0.15$--$5.9$. The RF signal is the amplified output field of the waveguide. We recorded it with an analog-to-digital converter (ADC) in 16-\textmu s segments. Before computing the power spectral density (PSD), we subtracted the coherent field averaged over the segments, so that the spectra contain only the incoherent emission, i.e., the field fluctuations \cite{abdumalikovDynamicsCoherentIncoherent2011}. The drive was switched off for the second 8~\textmu s of every segment, and the spectrum of that window was subtracted as the noise reference, similar to Ref.~\cite{luCharacterizingDecoherenceRates2021}. The central emission peak is about 100 times weaker than the amplifier noise, but averaging each trace over 16 repeated measurements of 18~min each gives a signal-to-noise ratio of about 200 per frequency bin. The spectral resolution of 0.14~MHz is finer than the smallest sideband spacing, 0.25~MHz, and much finer than the sideband width of about 2.5~MHz.

For the AT spectra, a weak probe at $\omega_p$ near the $\ket{e}$--$\ket{f}$ transition measures the transmission $S_{21}$ of the waveguide \cite{abdumalikovElectromagneticallyInducedTransparency2010} while the two tones drive the $\ket{g}$--$\ket{e}$ transition. We show the absorption $1-|S_{21}|$. Two maps were recorded with two instruments. One was taken with a vector network analyzer (VNA, $\omega_b/2\pi=0.25$--$10$~MHz, probe resolution 0.4~MHz). The other was taken with the ADC, used with the tone generator as a network analyzer ($0.0625$--$5$~MHz, probe resolution 0.2~MHz). The model is fitted to each map in full. We show the ADC map for $\omega_b/2\pi\le 5$~MHz and the VNA map above. Each AT map is normalized to a single reference transmission sweep without the $\ket{e}$--$\ket{f}$ line.

We fit the model to the three maps jointly and compute the spectra numerically from the master equation. For RF the model is the two-level atom, Eq.~(\ref{eq:ideal}) with $\Gamma_1$ and $\Gamma_\phi$. For AT it is a three-level atom: we add the level $\ket{f}$, which is coupled to $\ket{e}$ only by the probe and decays to it at the rate $\Gamma_{fe}=2\Gamma_1$ \cite{peropadre_scattering_2013}. Both tones share one $\Omega_R$, since their amplitudes are equal. All three datasets share one $\Gamma_1$, since the qubit frequency differed by only about 3~MHz between them. Each dataset (RF, AT-VNA, AT-ADC) has its own $\delta\omega_0$ and $\Gamma_\phi$, and each AT dataset its own $\ket{e}$--$\ket{f}$ line. The master equation and the computed spectra are given in the Supplemental Material \SMref. The joint fit gives $\Omega_R/2\pi=11.375\pm0.014$~MHz. The fitted central detuning of the RF map is small, $\delta\omega_0/2\pi = -0.30 \pm 0.03$~MHz. A Mollow triplet measured in the same run with the two tones coinciding ($\omega_b=0$) gives a close value, $\Omega_R/2\pi=11.23$~MHz, for in-phase tones.

\textit{Results: fluorescence.} --- Figure~\ref{fig:fluorescence}(a) shows the measured incoherent RF spectra versus the beat frequency. For a fast beat, the spectrum is a comb of sidebands at $\omega_c+l\omega_b$. At $\omega_b/2\pi=8$~MHz ($\omega_b/\Gamma_1=4.7$) the lines $l=0,\pm1,\pm2,\pm3$ are resolved [Fig.~\ref{fig:fluorescence}(c)]. For a strong drive (secular approximation), Yan \textit{et al.}\ \cite{yanControllableSidebandsResonance2023} derived a closed form of the spectrum. It assumes resonant tones and no pure dephasing. Notably, the PSD has the same form as the Mollow triplet of one tone with Rabi frequency $\Omega\gg\Gamma_1$ \cite{mollow_power_1969,astafiev_resonance_2010}:
\begin{equation}
S(\nu)=\frac{\hbar\omega_c \Gamma_1}{8\pi}\bigg[\frac{\gamma_c}{\nu^2+\gamma_c^2}+\sum_l A_l\,\frac{\gamma_s}{(\nu-\nu_l)^2+\gamma_s^2}\bigg],
\label{eq:mollow}
\end{equation}
with $\nu=\omega-\omega_c$, $\gamma_c=\Gamma_1/2$, $\gamma_s=3\Gamma_1/4$, and $\sum_l A_l=1$. Only the positions $\nu_l$ and the weights $A_l$ of the sidebands differ:
\begin{equation}
\begin{aligned}
&\text{Single tone:}&\nu_l&=l\Omega     &A_l&=\tfrac{|l|}{2} &l&\in\{0,\pm1\},\\
&\text{Two tones:} &\nu_l&=l\omega_b &A_l&=J_l^2(2\xi)       &l&\in\mathbb{Z},
\end{aligned}
\label{eq:yan}
\end{equation}
where $\xi=\Omega_R/\omega_b$. The first term of Eq.~(\ref{eq:mollow}), the same in both cases, carries half of the incoherent power. Its frequency does not depend on the dressed splitting, so the beat does not change it. The beat spreads only the other half of the energy, the two Mollow sidebands, over a comb with weights $J_l^2(2\xi)$. These weights are given by the matrix elements of the transitions between Floquet states. The full width of each sideband, $2\gamma_s=3\Gamma_1/2$, is that of the Mollow sidebands. 

As $\omega_b$ decreases, the sidebands move closer together and their power spreads over more of them. Neighboring lines start to overlap when their spacing reaches the linewidth, $\omega_b\approx3\Gamma_1/2$. By $\omega_b\approx\Gamma_1/2$ the comb is washed out. At $\omega_b/2\pi=1.25$~MHz ($\omega_b/\Gamma_1=0.74$) the sidebands are no longer resolved [Fig.~\ref{fig:fluorescence}(d)], and at 0.5~MHz ($\omega_b/\Gamma_1=0.3$) the continuous band is smooth [Fig.~\ref{fig:fluorescence}(e)]. This band spans the range between the Mollow sidebands measured with coinciding tones [gray in Fig.~\ref{fig:fluorescence}(e)], i.e., $\pm2\Omega_R$ about $\omega_c$. Apart from the central line, the band is highest at its edges, because the dressed splitting $2\Omega_R|\cos\omega_b t|$ changes most slowly near its maximum.

\begin{figure}[!tb]
    \centering
    \includegraphics[width=\columnwidth]{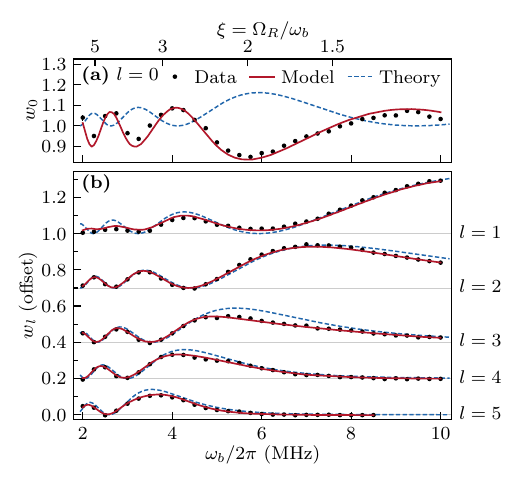}
    \caption{Weights of the RF lines at $\omega_c+l\omega_b$: data (dots), the fitted model analyzed in the same way (solid), and Eq.~(\ref{eq:yan}) (dashed). (a) Central line. (b) Sidebands $l=1$--5, offset vertically by 1.0, 0.7, 0.4, 0.2, and 0; gray lines mark $w_l=0$.}
    \label{fig:weights}
\end{figure}

\begin{figure*}[t]
    \centering
    \includegraphics[width=\textwidth]{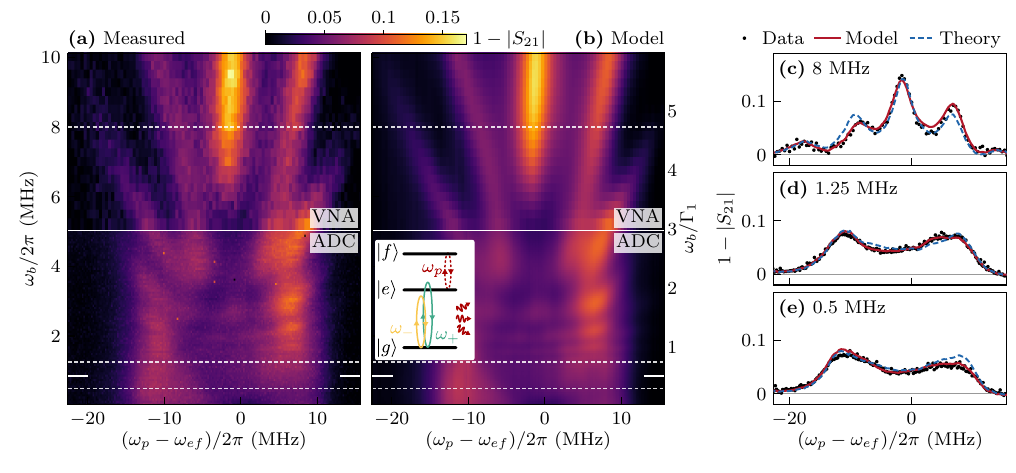}
    \caption{AT spectra of the $\ket{e}$--$\ket{f}$ transition. (a) Measured absorption $1-|S_{21}|$ versus $\omega_b$ and the probe detuning from the fitted $\ket{e}$--$\ket{f}$ line, and (b) the three-level-atom model, on one absolute color scale. Inset of (b): the tones drive $\ket{g}$--$\ket{e}$, and a weak probe at $\omega_p$ scans $\ket{e}$--$\ket{f}$. The ADC map ($\omega_b/2\pi\le5$~MHz) and the VNA map (above the solid line) differ in depth: at equal $\omega_b$ the ADC absorption is 15--25\% lower. Dashed lines, edge bars and right axis as in Fig.~\ref{fig:fluorescence}. (c)--(e) Cuts at the $\omega_b/2\pi$ given in each panel: data (dots), model (solid), and theory of Ref.~\cite{jakobAutlerTownesEffectMono1998} at $\delta\omega_0=0$, shifted by $\delta\omega_0/2$ (dashed).}
    \label{fig:autler}
\end{figure*}

The two-level-atom model [Fig.~\ref{fig:fluorescence}(b) and solid lines in (c)--(e)] reproduces the positions and heights of the sidebands, their envelope and their merging over the whole range of $\omega_b$. The fitted dephasing rate is $\Gamma_\phi/2\pi=0.07$~MHz. The closed form, Eqs.~(\ref{eq:mollow}) and (\ref{eq:yan}), at the fitted $\Omega_R$ and $\Gamma_1$, with no free amplitude (dashed lines), also gives the comb and the band at the measured height.

To compare the individual lines, we decompose the measured and the model spectra [Figs.~\ref{fig:fluorescence}(a) and \ref{fig:fluorescence}(b)] with $\omega_b/2\pi\ge2$~MHz into the lines of Eqs.~(\ref{eq:mollow}) and (\ref{eq:yan}), with their positions and widths fixed. This gives the weight $w_l$ of each line, in units of the prefactor of Eq.~(\ref{eq:mollow}) (Fig.~\ref{fig:weights}). Equation~(\ref{eq:yan}) predicts $w_l=J_l^2(2\xi)$ for the sidebands and $w_0=1+J_0^2(2\xi)$ for the central line. The sideband weights are in good agreement with $J_l^2(2\xi)$ [Fig.~\ref{fig:weights}(b)]. The weight of the central line ($l=0$) oscillates in antiphase with Eq.~(\ref{eq:yan}) [Fig.~\ref{fig:weights}(a)]. The model reproduces this behavior, so the discrepancy comes from the approximations behind Eq.~(\ref{eq:yan}), not from the device.

\textit{Results: Autler--Townes spectra.} --- The AT probe exhibits the same dressing from the level $\ket{e}$ (Fig.~\ref{fig:autler}). For a fast beat the $\ket{e}$--$\ket{f}$ absorption line splits into a comb of lines spaced by $\omega_b$ [Fig.~\ref{fig:autler}(c)]. For the same ideal drive, Jakob and Kryuchkyan \cite{jakobAutlerTownesEffectMono1998} give the probe absorption
\begin{equation}
S_\mathrm{AT}(\nu_p)\propto\sum_l\bigl[1-(-1)^lI\bigr]J_l^2(\xi)\,\frac{\gamma_l}{(\nu_p-l\omega_b)^2+\gamma_l^2},
\label{eq:jakob}
\end{equation}
with $\nu_p=\omega_p-\omega_{ef}$, $I=4J_0(2\xi)/[3+J_0(4\xi)]$ and $\gamma_l=\Gamma_{fe}/2+\Gamma_1[1+(-1)^lJ_0(2\xi)]/4$. The factor $1-(-1)^lI$ and the width $\gamma_l$ make the even and odd lines differ in height and width. As $\omega_b$ decreases, the lines merge. At $\omega_b/2\pi\lesssim1.25$~MHz they fill a band of width close to $2\Omega_R$ [Figs.~\ref{fig:autler}(d) and \ref{fig:autler}(e)]: the level $\ket{e}$ is spread over $(-\Omega_R,\Omega_R)$. The same model describes both AT maps [Fig.~\ref{fig:autler}(b), solid lines] with the same $\Gamma_1$. Equation~(\ref{eq:jakob}) with the fitted values (dashed lines) gives the symmetric comb and the band. 
Such a band of a dressed level is expected for bichromatic and modulated drives, just as the single-tone drive of a transmon gives an AT doublet \cite{baurMeasurementAutlerTownesMollow2009}. 
Two tones with a fast beat give no such doublet: the drive amplitude averages to zero over the beat, so a central line remains, with sidebands at $l\omega_b$. As $\omega_b$ decreases, the AT lines merge over the same range of $\omega_b$ as the RF sidebands.

The AT map also shows recurrent bands of low absorption [Fig.~\ref{fig:autler}(a)]. They reflect the oscillating weights of the even and odd Floquet probe transitions \cite{jakobAutlerTownesEffectMono1998}. The fitted central detuning of the AT runs, $\delta\omega_0/2\pi=-2.72$~MHz (VNA) and $-3.13$~MHz (ADC), shifts these bands. Single-tone AT doublets measured with the AT maps give a similar detuning, $-2.5$ to $-2.6$~MHz. The qubit frequency slightly differed between RF and AT, possibly because of a slow drift of the flux bias. This detuning alone reproduces the left--right asymmetry of the spectra, both the shift and the tilt of the band. The tilt changes sign at $\omega_b/2\pi\approx0.8$~MHz. For slower beats the spectrum is the time average of detuned AT doublets, whose stronger line lies below the $\ket{e}$--$\ket{f}$ line [Fig.~\ref{fig:autler}(e)]. For faster beats the detuning moves weight to the upper Floquet orders [Fig.~\ref{fig:autler}(c)].

\textit{Discussion.} --- Our measurements extend bichromatic RF from the resolved-sideband regime into the continuous-band one and confirm the predicted merging of the incoherent sidebands \cite{yanControllableSidebandsResonance2023}. While the sidebands are resolved, their weights follow $J_l^2(2\xi)$, including the zeros, as expected for transitions between Floquet states. The central line deviates from the closed form of Ref.~\cite{yanControllableSidebandsResonance2023}, but the numerical model reproduces it. Related sideband spectra appear when the transition frequency is modulated instead of the drive amplitude: sidebands and motional averaging in a frequency-modulated transmon \cite{liMotionalAveragingSuperconducting2013}, the change from unresolved to resolved sidebands in a quantum dot \cite{spinnlerQuantumDotCoupled2024}, and resolved incoherent sidebands of a flux-modulated transmon \cite{redchenkoTunableDirectionalPhoton2023}.

By changing only the two tones, the emission of the atom evolves from resolved sidebands to a continuous band, depending on the ratio $\omega_b/\Gamma_1$. The ratio $\Omega_R/\omega_b$ sets the power distribution among the sidebands. The Rabi frequency sets the width of the band, $4\Omega_R$ in emission and $2\Omega_R$ for the AT probe.

\textit{Conclusion.} --- Under two symmetric tones, the incoherent RF of a transmon changes from resolved Floquet sidebands to a continuous band between $\omega_c\pm2\Omega_R$ as the tone separation drops below the natural linewidth. An AT probe shows the level $\ket{e}$ spread over $(-\Omega_R,\Omega_R)$. Photon correlations of the symmetrically driven atom (anti- and hyperbunching) have been predicted for resolved sidebands \cite{jakobComparativeStudyHyperbunching2001}. Those of the continuous band are the natural next measurement.

\begin{acknowledgments}
\textit{Acknowledgments.} --- This work was performed using equipment of MIPT Shared Facilities Center.
\end{acknowledgments}

\textit{Data availability.} --- The data and code that support the findings of this article are openly available \cite{zenodoDataset}.

\textit{Conflicts of Interest.} --- The authors declare no conflict of interest.

\textit{AI Use Disclosure.} --- Claude Opus 5.5 and 5.6 (Anthropic) were used to write and debug the code for the simulations, the data analysis and the figures, to help draft and edit the text, and to check its consistency with the data. The authors directed this work, checked all code, results and text, and take full responsibility for the content.

\bibliography{references,dataset}

\end{document}


\title{Supplemental Material for ``Resonance Fluorescence and Autler--Townes Spectra of a Bichromatically Driven Artificial Atom''}

\author{V. V. \surname{Voskresenskii}}
 \email{voskresenskii.vv@phystech.edu}
 \affiliation{Laboratory of Artificial Quantum Systems, Moscow Institute of Physics and Technology, 141701 Dolgoprudny, Russia}

\author{A. Yu. \surname{Dmitriev}}
 \affiliation{Laboratory of Artificial Quantum Systems, Moscow Institute of Physics and Technology, 141701 Dolgoprudny, Russia}

\author{A. N. \surname{Bolgar}}
  \affiliation{Laboratory of Artificial Quantum Systems, Moscow Institute of Physics and Technology, 141701 Dolgoprudny, Russia}

\author{O. V. \surname{Astafiev}}
 \affiliation{Skolkovo Institute of Science and Technology, Nobel Street 3, 143026 Moscow, Russia}
 \affiliation{Laboratory of Artificial Quantum Systems, Moscow Institute of Physics and Technology, 141701 Dolgoprudny, Russia}

\author{A. V. \surname{Vasenin}}
 \affiliation{Laboratory of Artificial Quantum Systems, Moscow Institute of Physics and Technology, 141701 Dolgoprudny, Russia}
 \affiliation{Skolkovo Institute of Science and Technology, Nobel Street 3, 143026 Moscow, Russia}

\begin{abstract}
We describe the device and the measurement, the models fitted to the resonance-fluorescence (RF) and Autler--Townes (AT) maps, and the spectra computed from them. The model is a two-level atom for RF and a three-level atom, with an undriven upper level, for AT.
\end{abstract}

\maketitle

\section{Device and measurement}
\label{sec:device}

\textit{Sample.} The measurement scheme is the same as in Ref.~\cite{Vasenin2024CoherentPulses} (wiring diagram in its Supplemental Material). The sample was cooled to 30~mK. The thermal occupation at the qubit frequency, $n_\mathrm{th}\approx3\times10^{-4}$, is set to zero.

\textit{Tones.} One arbitrary waveform generator (AWG) plays both tones as sidebands at $50\MHz\mp\omega_b/2\pi$ of a local oscillator at $\omega_c/2\pi-50\MHz$, through a calibrated single-sideband IQ mixer. In all RF and AT runs $\omega_c/2\pi = 4978.3\MHz$. The waveform restarts every 16~\textmu s, and each tone completes an integer number of cycles in this time.

\textit{RF.} The output field is amplified, down-converted to the 50-MHz intermediate frequency (IF) and digitized. A GPU processor computes, for every 16-\textmu s segment, the mean field and the periodograms of two 7.2-\textmu s windows, one with the drive on and one with it off. A repeat averages $2^{26}$ segments (18~min). Without the subtraction of the mean field, the coherent emission of the atom at $\omega_c\pm3\omega_b$ would stand 30--70 standard deviations above the noise at $\omega_b/2\pi=4.75$--$7\MHz$. The measured spectra are zero there within $3\sigma$ at every $\omega_b/2\pi\ge1\MHz$.

\textit{AT.} The VNA map was taken at $-45$~dBm probe power, with an IF bandwidth of 1~Hz and 10 averages (101 probe points). The ADC map was taken with a network analyzer made of the AWG and the digitizer, at $-40$~dBm, 64~kHz and 120\,000 averages (201 probe points). Both probe powers are given at the input of the setup, not at the sample. The reference sweep of each map is smoothed over two probe bins before the division. Below $\omega_b/2\pi\approx0.4\MHz$ (VNA) or $0.2\MHz$ (ADC, the traces at 0.0625--0.1875~MHz) the probe step exceeds the spacing of the AT comb. The AT lines are wider than $\Gamma_1$ and far wider than the step, so the comb has already merged there by its own linewidth. 

\textit{$\omega_0$ and $\alpha$.} The qubit frequency is $\omega_0=\omega_c+\delta\omega_0$ with the fitted $\delta\omega_0$ of each map. The anharmonicity is the fitted $\ket{e}$--$\ket{f}$ line minus $\omega_0$ of the AT fits: $\alpha/2\pi=-346.2\MHz$ (VNA) and $-345.7\MHz$ (ADC).

\section{Model and spectra}
\label{sec:model}

\textit{Master equation.} The fitted models are built on the two-level atom of Eq.~(1) of the main text. The density matrix obeys the Lindblad master equation~\cite{carmichaelStatisticalMethodsQuantum1999}
\begin{equation}
\dot\rho = \Lop(t)\rho = -\frac{i}{\hbar}[\hat H(t), \rho] + \sum_c \Dop[\hat C_c]\rho, \qquad
\Dop[\hat C]\rho = \hat C\rho\hat C^\dagger - \tfrac12\{\hat C^\dagger\hat C, \rho\},
\label{eq:master}
\end{equation}
with the collapse operators
\begin{equation}
\hat C_1 = \sqrt{\Gamma_1}\,|g\rangle\langle e|, \qquad
\hat C_\phi = \sqrt{2\Gamma_\phi}\,\hat n, \qquad \hat n = \sum_n n|n\rangle\langle n| ,
\label{eq:cops}
\end{equation}
where $n = 0, 1, 2$ labels $|g\rangle, |e\rangle, |f\rangle$. The coherence $\rho_{jk}$ dephases at the rate $\Gamma_\phi(j-k)^2$, so the $\ket{g}$--$\ket{e}$ coherence decays at $\Gamma_1/2+\Gamma_\phi$. For RF the atom has the two levels $\ket{g}$ and $\ket{e}$. For AT we add the level $\ket{f}$ at the $\ket{e}$--$\ket{f}$ transition frequency $\omega_{ef}$, which makes it a three-level atom. The drive does not couple it, and it decays to $\ket{e}$ through $\hat C_{fe}=\sqrt{\Gamma_{fe}}\,|e\rangle\langle f|$ with $\Gamma_{fe}=2\Gamma_1$. The $\ket{e}$--$\ket{f}$ coherence then decays at $3\Gamma_1/2+\Gamma_\phi$ and the $\ket{g}$--$\ket{f}$ coherence at $\Gamma_1+4\Gamma_\phi$. The Liouvillian $\Lop(t)$ is periodic with the period $T_b = 2\pi/\omega_b$. For our parameters the evolution over one period has a single fixed point, the periodic steady state, which every initial state approaches~\cite{chenPeriodicallyDrivenOpen2024}. The Hamiltonian has the symmetry $\hat H(t+T_b/2)=\hat U\hat H(t)\hat U$ with $\hat U=(-1)^{\hat n}$. Hence the mean dipole contains only odd harmonics of $\omega_b$.

\textit{Period average.} All spectra are averages over one period of the steady state, $\avg{f} = T_b^{-1}\int_0^{T_b} f(t)\,dt$. The two-time correlators are evaluated with the quantum regression theorem~\cite{carmichaelStatisticalMethodsQuantum1999}.

\textit{Resonance fluorescence.} We compute the power spectral density of the incoherent emission on the $\ket{g}$--$\ket{e}$ transition, $S(\nu)$ of Eq.~(2) of the main text~\cite{mollow_power_1969,carmichaelStatisticalMethodsQuantum1999}, with $\hat\sigma_- = |g\rangle\langle e|$, $\hat\sigma_+ = \hat\sigma_-^\dagger$ and the detuning $\nu = \omega - \omega_c$:
\begin{equation}
S(\nu) = \frac{\hbar\omega_c\Gamma_1}{2\pi}\,\mathrm{Re}\int_0^\infty d\tau\, e^{i\nu\tau}\,
\avg{\langle\hat\sigma_+(t)\hat\sigma_-(t+\tau)\rangle - \langle\hat\sigma_+(t)\rangle\langle\hat\sigma_-(t+\tau)\rangle} .
\label{eq:SRF}
\end{equation}
The coherent part consists of $\delta$ lines at $\nu = \pm(2k+1)\omega_b$ (the odd harmonics of the dipole) and is not included in $S(\nu)$.

\textit{Autler--Townes probe.} A weak probe at $\omega_p$ near the $\ket{e}$--$\ket{f}$ transition measures the absorptive part of the linear response of that transition. For a driven system it is given by the Fourier transform of the commutator correlation function~\cite{mollowStimulatedEmissionAbsorption1972}:
\begin{equation}
S_\mathrm{AT}(\nu_p) = \mathrm{Re}\int_0^\infty d\tau\, e^{i(\omega_p-\omega_c)\tau}\,
\avg{\langle[\hat\sigma_{ef}(t+\tau), \hat\sigma_{fe}(t)]\rangle} ,
\label{eq:SAT}
\end{equation}
with $\nu_p = \omega_p-\omega_{ef}$, $\hat\sigma_{ef} = |e\rangle\langle f|$ and $\hat\sigma_{fe} = \hat\sigma_{ef}^\dagger$. The operators are in the frame rotating at $\omega_c$, and the bare $\ket{e}$--$\ket{f}$ line lies at $\nu_p = 0$. $S_\mathrm{AT} > 0$ means absorption, which requires population in $|e\rangle$.

\bibliography{references}